\documentclass[runningheads]{llncs}
\usepackage[T1]{fontenc}
\usepackage{graphicx}
\usepackage[utf8]{inputenc}
\usepackage{textcomp}
\usepackage{amssymb}
\usepackage{float} 
\begin{document}
\title{Detecting Lymph Node Metastasis in Micro-CT: Radiomic vs. Foundation-model Representations}
\author{Garance Haefliger*\inst{1,2}\orcidID{0009-0001-9955-2440} \and
Javier Garcia Baroja\inst{3,4,5}\orcidID{0009-0009-3984-8723} \and
Gil Coelho Tavares\inst{5,6}\orcidID{0009-0001-1887-2785} \and
Nina Baumgartner\inst{3,4,5}\orcidID{0009-0005-6815-633X} \and
Ekaterina Sedykh\inst{3,4,5}\orcidID{0000-0002-0972-3008} \and
Robert Zboray\inst{6,7}\orcidID{0000-0003-0811-7396} \and
Inti Zlobec\inst{3,4}\orcidID{0000-0001-6741-3000} \and
Henning Müller\inst{1,8}\orcidID{0000-0001-6800-9878} 
}
\titlerunning{Detecting lymph node metastasis in micro-CT}
\authorrunning{G. Haefliger et al.}
\institute{
Informatics Institute, University of Applied Sciences Western Switzerland (HES-SO
Valais/Wallis), Sierre, Switzerland \\
\email{garance.haefliger@hevs.ch} \and
Department of Computer Science, University of Geneva, Geneva, Switzerland \and
Institute of Tissue Medicine and Pathology, University of Bern, Bern, Switzerland \and
Department of Digital Medicine, University of Bern, Bern, Switzerland \and
Graduate School for Cellular and Biomedical Sciences, University of Bern, Bern, Switzerland \and
Center for X-ray Analytics, Empa,
Dübendorf, Switzerland \and
ARTORG Center, University of Bern, Bern, Switzerland \and
Medical Faculty, University of Geneva, Geneva, Switzerland
 }
\maketitle              %
\begin{abstract}
Nodal metastases are central to cancer staging and guide treatment decisions. Histopathology examines a few sections of a formalin-fixed paraffin-embedded (FFPE) block, so metastases lying between or beyond the sampled levels may go undetected. Micro-computed tomography (micro-CT) images the whole block in 3D, capturing the entire node, and, acquired before the first histology cut, can direct sectioning towards the most informative planes. However, X-ray contrast lacks the specificity of H\&E staining and which representation of a patch carries a metastasis signal is unknown. We assembled 441 phase-contrast micro-CT patches of 1200 µm from 43 lymph nodes in 13 colorectal cancer blocks, one per patient, each paired with an H\&E section. Labels were transferred by automatic registration from metastasis masks produced on the H\&E by a segmentation model. We compared radiomic descriptors against frozen features of 22 encoders pretrained on pathology, natural, biomedical and radiology images. Learned representations distinguished metastases and consistently outperformed radiomics: natural-image encoders exceeded it by a median 0.11 AUC and the best of the 22 (DINOv3 ViT-S/16) reached 0.84 (95\% CI 0.74-0.89) against 0.67 (0.51-0.74). Natural-image pretraining outperformed pathology-, biomedical- and radiology-specific corpora. Calcifications, present in 28\% of metastatic patches and 2\% of tumor-free ones, predicted the label on their own (AUC 0.63), so part of the discrimination reflects mineralization rather than tissue structure, though most survived their exclusion (0.73 and 0.58).

\end{abstract}

\section{Introduction}

Nodal metastases are among the strongest prognostic factors in colorectal cancer, and their presence is established by histological examination of resected lymph nodes. In routine practice, lymph nodes are processed as formalin-fixed paraffin-embedded (FFPE) blocks and examined using hematoxylin and eosin (H\&E)-stained sections obtained at selected levels through the tissue. Thus, histological assessment samples the node rather than examining its entire three-dimensional volume, and metastases located between or beyond the examined tissue levels may go undetected, resulting in the node being classified as negative. Previous studies using whole-block micro-computed tomography (micro-CT) have demonstrated that nodal metastases may be missed by routine histological examination \cite{tajbakhsh_follicular_2025,yoshida_pathological_2022}. Among three-dimensional modalities such as light-sheet or confocal microscopy, micro-CT is the most practical route, since it requires no deparaffinization, clearing or staining and images the entire block rather than a small punch. Scanned before the first section is cut, it could in principle predict the depth at which metastases are most probable and direct sectioning there \cite{tajbakhsh_follicular_2025}.

Micro-CT of paraffin blocks has already proved diagnostically informative: thyroid blocks were assessed visually for capsular invasion, vascular invasion and nodal metastasis volume \cite{tajbakhsh_3d_2024,tajbakhsh_follicular_2025,xu_detection_2020}. Quantitative readouts followed two routes: thresholding structural descriptors directly \cite{cangir_microcomputed_2024,sevim_can_2026}, or training a classifier on radiomic features, on thyroid tissue microarrays \cite{tajbakhsh_3d_2026} and breast biopsies \cite{brahimetaj_improved_2022}. Moreover, clinical CT radiomics predicts nodal metastasis in colorectal cancer at roughly 1 mm voxels \cite{wu_radiomics-based_2025}, two orders of magnitude coarser than the volumes used here. In  \cite{cangir_microcomputed_2024,sevim_can_2026}, the regions analyzed were placed manually and chosen to contain abundant, unambiguous tumor. Where a classifier was trained, the labeled unit was the whole imaged object, a 600 µm punch \cite{tajbakhsh_3d_2026} or a whole biopsy sample \cite{brahimetaj_improved_2022}. Our patches are extracted on a regular grid, labeled automatically from a registered H\&E section \cite{garcia-baroja_metassist_2026}, and metastasis may occupy a few percent of the tissue. Direct annotation of micro-CT is possible in principle, but transfer from the registered section is the more convenient route, since the modality is absent from clinical training and separates tissue types far less clearly than staining does. \looseness=-1

The remaining obstacle is representational. In 2D pathology, foundation models trained on large H\&E corpora transfer readily to specialized low-data tasks; no equivalent exists for micro-CT of FFPE tissue, so any model must borrow a representation from another domain or fall back on hand-crafted descriptors. TriPath \cite{song_analysis_2024} encodes micro-CT patches with a ResNet-50 pretrained on action-recognition video and reports that natural-image and video pretraining transfers better than radiology or histology pretraining. VORTEX \cite{almagro-perez_ai-driven_2025} follows this conclusion with an ImageNet-pretrained ViT-B/16. Both target prostate prognosis rather than detection, and few backbones were compared, so which representation carries metastasis signal here remains open. The question is not settled by X-ray contrast alone. In unstained FFPE material, the soft tissue occupies a narrow band with heavily overlapping gray-level distributions, so tissue classes are unlikely to separate on intensity. What a representation can recover depends on structure. Calcification is the exception, denser than any soft tissue, read directly from the X-ray signal and conveyed poorly by staining. It co-occurs with metastatic deposits and often lies within them, so it cannot be masked out, and a representation may exploit it in place of tissue architecture. 

We therefore compared two representation families on identical data under one protocol: probes on radiomic descriptors, and probes on frozen features from pathology-, natural-image-, biomedical- and radiology-pretrained encoders. We then tested which patch properties drive the residual errors. With 13 blocks, the study is a feasibility assessment rather than a full performance claim.

\section{Materials and methods}
\subsection{Cohort, histology and annotation}
Thirteen FFPE blocks, one per patient, were retrieved retrospectively from the archives of the Institute of Tissue Medicine and Pathology, University of Bern (colorectal cancer resections, 2002-2019; cantonal ethics approval b2021-00033). Each block contains one or several lymph nodes. A fresh H\&E section was cut from each block immediately before scanning at 3-4 µm, stained automatically and digitized at 40-80× on a 3DHISTECH P250 or P1000 scanner. Metastasis masks were produced on each whole-slide image by MetAssist 2.0 \cite{garcia-baroja_metassist_2026} and served as the reference standard. This reference is a model output rather than a pathologist annotation and is defined in the H\&E plane alone, so its transfer to micro-CT is bounded by registration accuracy.

\subsection{Acquisition, reconstruction and calibration}

Blocks were imaged intact, without the cassette, on a Waygate Phoenix v|tome|x m Neo equipped with a microfocus tube and a Dynamic 41|100 flat-panel detector. The detector combines a CsI scintillator with a 4096 × 4096 pixel matrix at a native pixel size of 100 µm. Scans were acquired at 40 kVp and 406 µA, with reconstructed voxel sizes down to approximately 4 µm. Acquisition parameters were identical across the cohort. Projections were processed by Paganin phase retrieval \cite{paganin_simultaneous_2002}, and volumes were reconstructed as 16-bit images by the standard FDK algorithm \cite{feldkamp_practical_1984}. Image formation is governed by the interaction between the X-ray wave field and the object, described by the local complex refractive index $n(\lambda) = 1 - \delta(\lambda) + i\beta(\lambda)$. For soft tissue at hard X-ray wavelengths, the ratio $\delta/\beta$ can reach a few hundred, so phase contrast is considerably more sensitive than attenuation contrast \cite{tajbakhsh_3d_2024,tajbakhsh_follicular_2025,tajbakhsh_3d_2026}. This matters here, since lymph nodes consist largely of low-attenuation adipose tissue. 

Biological variations required calibration per block against two materials fixed by the embedding protocol: a linear map assigned air to 0 and paraffin to 4000, with both anchors located automatically from the histogram modes. Patches extracted from the calibrated volumes were then rescaled to 0-255 between paraffin at 4000 and an upper bound of 10200. Every intensity threshold quoted below is on this patch scale.

\subsection{Registration and patch extraction}
Labels were transferred using an unsupervised multi-stage registration pipeline, optimized by instance-wise gradient descent: a block-level search over plane position and orientation, then per-node oblique plane selection with affine and constrained deformable refinement, and finally per-patch axial refinement. Mutual information is the optimization criterion and its value is not comparable across blocks, so it cannot serve as an accuracy measure. No manual landmarks exist, so target registration error could not be quantified, and visual inspection showed tissue boundaries agreeing to within a few voxels. 

Non-overlapping patches of 1200 × 1200 µm were extracted in the registered plane and retained where tissue occupies at least 70\% of the field. Reconstructed voxel size differs between blocks, from 4.25 to 7.70 µm/px, so a patch spans from 156 to 282 px; 1200 µm was chosen as a field large enough to retain usable detail at the coarsest reconstruction. A patch is positive when its annotated metastatic area fraction exceeds 1\%. This yielded 441 patches, 260 positive and 181 negative, from 43 nodes in 13 blocks. Each patch was additionally flagged for blood (erythrocytes segmented from the per-pixel stain direction in optical density, the excess of blue over red absorption, by a slide-relative hysteresis threshold) and for calcification (a connected component of at least four saturated micro-CT pixels). \looseness=-1

\subsection{Representations compared}
All representations consumed the same patch table, filtering and cross-validation partition. Every feature matrix (radiomic, learned) was scored with the same probe: L2-regularized logistic regression with balanced class weights. Alternative heads (SVM, random forest, decision tree, XGBoost) were run on both families.

\subsubsection{Radiomics} Patches were resampled to the coarsest pixel size in the cohort (7.70 µm) and low-pass filtered for mask computation only (Gaussian, $\sigma$ = 1 px). We extracted the standardized PyRadiomics set (first-order, 2D shape, GLCM, GLRLM, GLSZM, GLDM, NGTDM; bin width 8, forced 2D), giving 102 features per patch, or 93 where 2D shape is excluded. Because these descriptors were defined on a binarized object, the threshold was a design choice. We compared four strategies: a single Otsu threshold fitted once on the pooled patch histograms constrained to [20, 65]; a per-patch Otsu threshold under the same constraint; the paraffin level used directly (25); and the whole patch without any threshold. The last two yielded masks that were empty or that covered the entire field, which PyRadiomics cannot measure, so every patch was padded with a one-pixel frame before extraction. Shape features were dropped in these two arms, as they would otherwise describe the frame rather than the tissue. Laplacian-of-Gaussian ($\sigma$ = 15 and 30 µm), Haar wavelet (LL, LH, HL), logarithm, square-root, gradient, exponential and square channels were compared under the same protocol. Feature selection combined univariate Mann-Whitney testing with Benjamini-Hochberg correction at $\alpha$ = 0.05, decorrelation at Spearman |$\rho$| = 0.9, and Boruta ($\alpha$ = 0.01, at most 100 iterations, tentative features discarded). Because selection is supervised, it was refitted independently within each training fold rather than pooled over the whole cohort. Two baselines bounded what was achievable without structure: the patch mean alone, and the concatenation of mean, standard deviation, p10 and p90.

\subsubsection{Frozen probes} Each backbone was run once in inference mode and kept frozen. Micro-CT patches were windowed to three-channel 8-bit images and resized to each model's native input size. The candidate set spanned general-purpose (DINOv3 ViT and ConvNeXt variants, and a satellite-pretrained DINOv3 as an off-domain control \cite{simeoni_dinov3_2025}), pathology (UNI2 \cite{chen_towards_2024}, Virchow2 \cite{zimmermann_virchow2_2024}, CONCH v1.5 \cite{lu_visual-language_2024}, H-optimus-0 \cite{saillard_h-optimus-0_2024}, Phikon-v2 \cite{filiot_phikon-v2_2024}, Prov-GigaPath \cite{xu_whole-slide_2024}), radiology (RadImageNet ResNet-50/DenseNet-121/Inception-v3 \cite{mei_radimagenet_2022}, RAD-DINO \cite{perez-garcia_exploring_2025}) and general biomedical (BiomedCLIP \cite{zhang_biomedclip_2025}, MedImageInsight \cite{codella_medimageinsight_2024}) encoders, alongside ImageNet baselines (ResNet-50, ViT-B/16). Embeddings were reduced by standardization and PCA to 50 components, both fitted on training rows only.

\subsection{Evaluation}
All numbers were pooled out-of-fold AUC over the full patch set, scored by 5-fold cross-validation grouped at the block level. Sensitivity and specificity were reported at a fixed operating point of p $\geq$ 0.5. Intervals were 95\% block bootstraps (4000 resamples), and paired comparisons used an exact block-swap permutation test with Benjamini-Hochberg correction within each comparison set.

\section{Results}

\subsection{Radiomics probes}
All comparisons below are on the full PyRadiomics descriptor set (93 features; 102 for the Otsu masks, which add nine 2D shape descriptors) if not specified, so that each choice is judged on the same representation. 

Of five classification heads, L2-regularized logistic regression was retained: on the reported configuration it gave the highest pooled AUC (0.672, 95\% CI 0.514-0.740), ahead of random forest (0.655; $\Delta$ -0.017, p = 0.99), XGBoost (0.618; $\Delta$ -0.054, p = 0.98), SVM (0.481; $\Delta$ -0.191, p = 0.49) and a single decision tree (0.473; $\Delta$ -0.199, p = 0.23).

Taking the paraffin level directly as the threshold (25) gave the highest AUC, 0.672, ahead of a per-patch Otsu threshold constrained to [20, 65] (0.668, $\Delta$ -0.004, p = 0.94), the whole patch with no threshold (0.621, $\Delta$ -0.051, p = 0.97) and a single Otsu threshold fitted once on the pooled patch histograms under the same constraint (0.600, $\Delta$ -0.072, p = 0.69), and also the best balanced accuracy (0.604 against 0.566-0.588). Image filtering gave a modest gain (all filters concatenated: 0.680, $\Delta$ +0.008, p = 0.89), obtained by moving the operating point towards sensitivity at a cost in specificity (0.838/0.392, against 0.688/0.519 unfiltered); discretizations changed nothing (bin width 4: 0.671; bin width 16: 0.671; both p $\geq$ 0.96). Resampling every patch to the best encoder's 224×224 grid left the radiomics arm unchanged (0.652, $\Delta$ -0.020, p = 0.51), so the gap between arms is not attributable to input resolution. None of these differences is resolved by the 13 blocks, so the reported configuration is the best point estimate rather than a demonstrated optimum.

\begin{figure}[!t]
\centering
\includegraphics[width=0.82\textwidth]{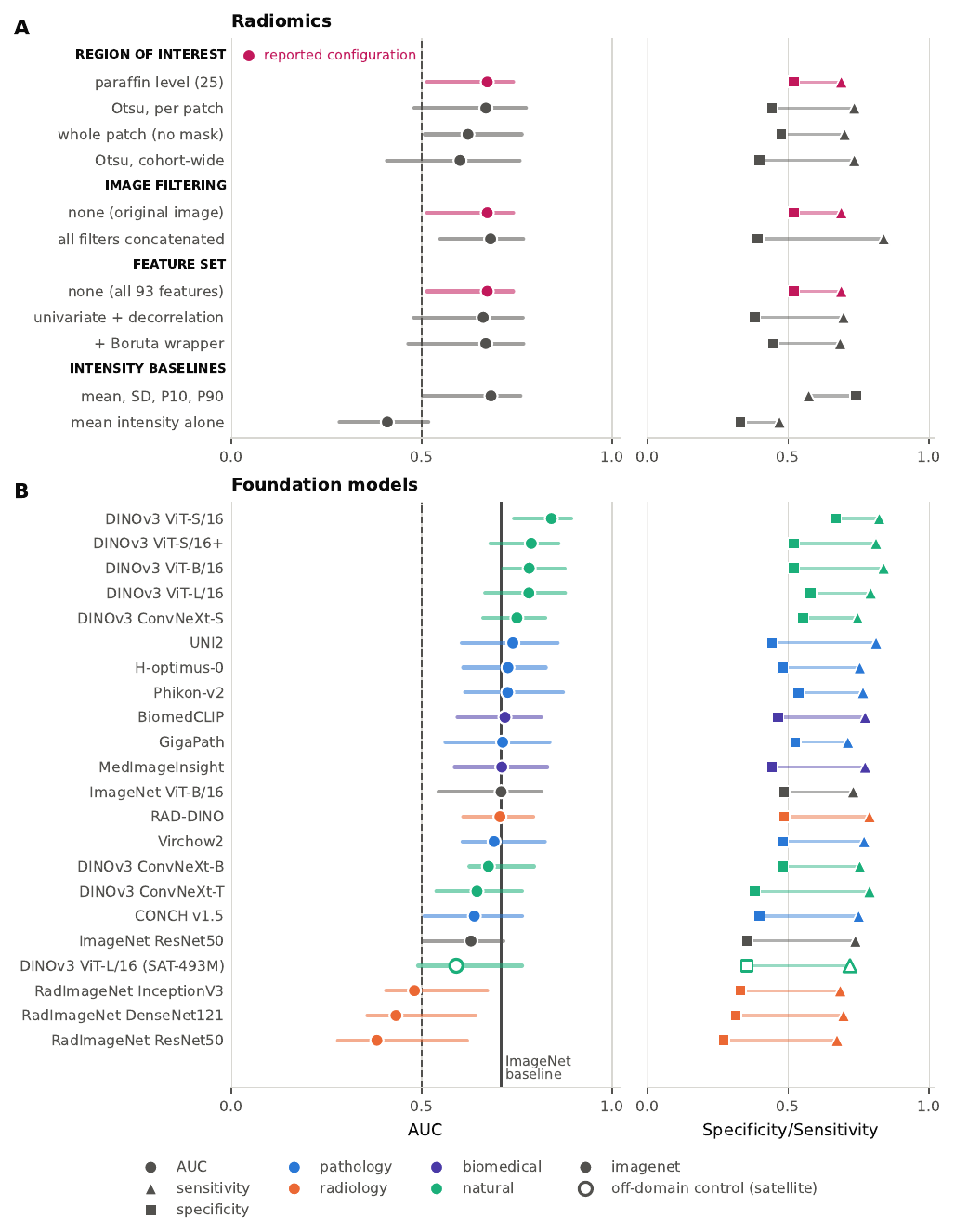}
\caption{Pooled out-of-fold AUC (95\% CI bootstrapped over 13 blocks) with sensitivity and specificity, for a logistic probe on radiomic features (A) and on frozen embeddings at PCA 50 (B).} \label{fig1}
\end{figure}

Restricting the descriptor set did not help. The pooled funnel retained 76 features after Mann-Whitney testing with Benjamini-Hochberg correction, 29 after Spearman decorrelation (|$\rho$| < 0.9) and 27 after Boruta, yet refitting it inside each training fold gave 0.668 ($\Delta$ -0.004, p = 0.87), and every selection arm scored at or below the unselected set. Selection was also unstable: 15 to 27 features per fold, 43 distinct features chosen at least once and only five in all five folds: first-order skewness (univariate AUC 0.785, higher in metastasis), GLCM inverse difference normalized (0.715, higher), GLCM difference variance (0.677, higher), the first-order 10th percentile (0.656, lower) and GLSZM gray-level non-uniformity (0.617, lower). Mean patch intensity alone is uninformative (0.409, 95\% CI 0.284-0.517) while a four-descriptor summary (mean, SD, 10th and 90th percentile) reaches 0.681, so the signal lies in the shape of the intensity distribution rather than in overall density, consistent with skewness being the strongest single descriptor. All the main results are displayed in Fig. \ref{fig1}A.

\subsection{Frozen probes}
Twenty-two vision encoders were probed on the micro-CT patches under five heads and five PCA settings. The L2-regularized logistic regression head dominated, by a median 0.075 to 0.098 AUC over the SVM, decision tree, random forest and XGBoost (Wilcoxon over the encoder × PCA cells, all p $\leq$ 4×10$^{-15}$). The number of retained principal components had a modest effect (Friedman p = 0.026): 50 components was indistinguishable from 25 (Wilcoxon over the encoders, median $\Delta$ +0.011, p = 0.22) and from 10 ($\Delta$ +0.009, p = 0.97), and better than 100 ($\Delta$ -0.017, p = 0.01) or no reduction ($\Delta$ -0.037, p = 0.023), with the encoder ranking reasonably preserved at 25 components and above (Spearman $\rho$ = 0.77-0.87) but less so at 10 ($\rho$ = 0.68); all results below use 50 components and every encoder comparison that follows is a block-swap permutation test over the 13 blocks. The best encoder was DINOv3 ViT-S/16 (0.840, 95\% CI 0.742-0.892; sensitivity 0.823, specificity 0.669), followed by DINOv3 ViT-S/16+ (0.787), ViT-B/16 (0.782) and ViT-L/16 (0.781). Grouped by pretraining domain, natural-image encoders led (median 0.781, satellite control excluded), ahead of pathology (0.719), broad-biomedical (0.714) and supervised ImageNet (0.669), while radiology encoders were worst (0.456). That the corpus nonetheless matters is shown by an internal control, the same DINOv3 ViT-L/16 pretrained on satellite rather than photographic imagery losing 0.191 AUC (95\% CI 0.067-0.260, p = 0.007). Narrowing the window before the 8-bit conversion gains tissue contrast (×1.7 at an upper bound of 150, ×2.1 at 120) but saturates the calcifications to a single level; the best encoder (DINOv3 ViT-S/16) was insensitive to the window (AUC 0.840, 0.830 and 0.843 at 255, 150 and 120). On the paired H\&E sections the same probes were near-ceiling: UNI2 reached 0.985 (0.950-0.995; sensitivity 0.935, specificity 0.945) and three encoders exceeded 0.95, far above the best micro-CT encoder ($\Delta$ +0.145, p = 0.0002), though the patch labels derive from the H\&E annotation, so this is better read as a label-quality ceiling than a modality comparison. All the main results are displayed in Fig. \ref{fig1}B.

\subsection{Error analysis and confound testing}

\begin{figure}[!t]
\centering
\includegraphics[width=0.8\textwidth]{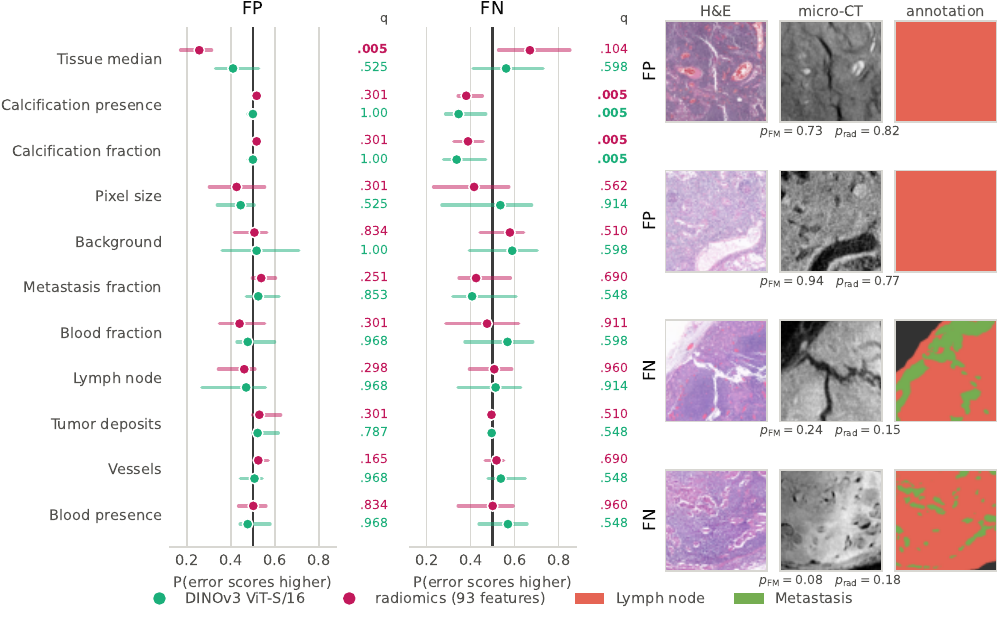}
\caption{Left: probability that a misclassified patch outranks a correctly classified one of the same class (0.5 = no association); dots with 95\% CI bootstrapped over the 13 blocks. q, Benjamini-Hochberg FDR across the eleven properties of that panel, bold below 0.05. Right: Four patches misclassified by both arms, each shown as the H\&E patch, the registered micro-CT patch and the metastasis segmentation mask.} 
\label{fig2}
\end{figure}

Each misclassified patch was compared with the correctly classified patches of its own class, scoring eleven candidate properties by the probability that an error ranked above a correct one, with 95\% intervals bootstrapped over the 13 blocks and Benjamini-Hochberg correction (Fig. \ref{fig2}). Calcification, present in 27.7\% of the 260 metastatic patches and in 1.7\% of the 181 tumor-free ones, predicted the label on its own (0.630, 0.520-0.682); both arms accordingly missed the uncalcified deposits (0.380 and 0.345, q = 0.005), so part of the discrimination reflects mineralization rather than morphology. Restricting the evaluation to the 366 uncalcified patches cost both arms (0.795 and 0.610), and refitting both on that cohort cost more (0.734 and 0.581). Both margins remained close to the full-set value (+0.185 and +0.153 against +0.168, both p $\leq$ 0.014), so mineralization inflates both arms without explaining the gap between them. Erythrocyte content neither predicted the label (0.494, 0.337-0.610) nor concentrated in either arm's errors (all q $\geq$ 0.30). The arms diverge on patch composition: radiomics false-alarmed on the least dense patches (0.256, q = 0.005; median tissue intensity 43 against 52). With 13 blocks only large effects are resolvable, so the shared nulls are bounded negatives.

\section{Discussion}
Metastases are detectable in 2D micro-CT patches, and performance depends on the representation. Natural-image encoders exceeded radiomic descriptors, by a median 0.11 AUC, and the best reached 0.84 against 0.67. The inspectability of hand-crafted descriptors is therefore not free. Natural-image pretraining outperformed every medical pretraining domain, and the satellite-pretrained control showed that the corpus carries that difference. Mineralization contributes to both arms, since calcification predicted the label on its own, but excluding calcified patches left the gap between arms intact, so it is not what separates the representations. 

The task is framed as patch classification rather than segmentation for two reasons. The reference masks are defined from the H\&E plane and reach the micro-CT only through registration, so their boundaries follow the tissue to within a few voxels; a patch label absorbs this displacement, whereas a delineation objective would be trained against it. Deposits are also far less sharply bounded in X-ray images than in H\&E, so placing an outline is intrinsically harder than deciding presence. Localization is in turn limited to the 1200 µm grid, a floor set by the coarsest reconstruction in the cohort rather than by the method, and finer acquisition would be required to lower it.

Limitations are those of scope. Thirteen blocks from one institution gave intervals of ±0.08 to ±0.11, so only large effects are resolvable, and of eleven candidate properties nothing beyond calcification and tissue density survived multiplicity correction. Selecting the best of 22 encoders biases 0.84 upward, so the family-level gap, a median 0.11 AUC over radiomics, is the more robust claim than any single encoder's value. Every block contains metastasis and 59\% of patches are positive, so the sensitivity and specificity reported here do not transfer to the low-prevalence setting in which such a tool would be used. The reference standard is a model output rather than a pathologist annotation, and it is defined in one plane only, which also restricts the analysis to 2D.

Three extensions follow. Thin axial slabs are the smallest extension in depth for which the label remains defensible, and would test what the 2D restriction costs. Deeper re-sectioning would validate depth predictions against histology directly. The gap to the in-plane H\&E result (0.840 against 0.985) admits two readings: that borrowed encoders are mismatched to the modality, or that a single micro-CT plane, an order of magnitude coarser than the paired histology section, carries less of the signal. The 0.985 is not a true ceiling, since the labels are derived from the same sections, but the gap is wide enough not to exclude either reading. Self-supervised pretraining on unlabeled block volumes would test it directly. %
\section{Conclusion}
Metastases are detectable in 2D micro-CT patches of FFPE lymph node blocks with an AUC of 0.840, well above chance but below the 0.985 the same probes recover in the H\&E plane from which the labels derived. Frozen features from general-purpose self-supervised encoders outperformed radiomic descriptors by a median AUC difference of 0.11 across natural-image backbones and by 0.17 for the best of 22 models. Calcifications inflate both arms, a proxy for deposits rather than a reading of tissue structure, but do not account for the difference between them. With 13 blocks, this is feasibility evidence rather than a performance claim. %

\bibliography{metastasis_paper_min}

\end{document}